\documentclass[
reprint,
superscriptaddress,
 amsmath,amssymb,
aps,
prl,
floatfix,
]{revtex4-2}

\usepackage[table]{xcolor}
\usepackage{xcolor}
\usepackage{multirow}
\usepackage{tabularx}
\usepackage{minted}
\usepackage{graphicx}
\usepackage{dcolumn}
\usepackage{bm}
\usepackage{hyperref}

\begin{document}

\preprint{Te123 Electron Capture}

\title{First Observation of $^{123}$Te L1-Shell and K-Shell Electron Capture}

\author{D.~Q.~Adams}
\affiliation{Department of Physics and Astronomy, University of South Carolina, Columbia, SC 29208, USA}
\author{C.~Alduino}
\affiliation{Department of Physics and Astronomy, University of South Carolina, Columbia, SC 29208, USA}
\author{K.~Alfonso}
\affiliation{Nuclear Science Division, Lawrence Berkeley National Laboratory, Berkeley, CA 94720, USA}
\author{F.~T.~Avignone~III}
\affiliation{Department of Physics and Astronomy, University of South Carolina, Columbia, SC 29208, USA}
\author{O.~Azzolini}
\affiliation{INFN -- Laboratori Nazionali di Legnaro, Legnaro (Padova) I-35020, Italy}
\author{G.~Bari}
\affiliation{INFN -- Sezione di Bologna, Bologna I-40127, Italy}
\author{F.~Bellini}
\affiliation{Dipartimento di Fisica, Sapienza Universit\`{a} di Roma, Roma I-00185, Italy}
\affiliation{INFN -- Sezione di Roma, Roma I-00185, Italy}
\author{G.~Benato}
\affiliation{Gran Sasso Science Institute, L'Aquila I-67100, Italy}
\affiliation{INFN -- Laboratori Nazionali del Gran Sasso, Assergi (L'Aquila) I-67100, Italy}
\author{V.~Berest}
\affiliation{Department of Physics, University of California, Berkeley, CA 94720, USA}
\author{M.~Beretta}
\affiliation{INFN -- Sezione di Milano Bicocca, Milano I-20126, Italy}
% ...
\collaboration{CUORE Collaboration}

\date{\today}
\begin{abstract}

The electron capture decay of $^{123}$Te to $^{123}$Sb is a second forbidden unique transition with a low Q-value of 51.912(67) keV. 
In this paper, we present the first observation of $^{123}$Te L1- and K-shell electron capture with the Cryogenic Underground Observatory for Rare Events (CUORE). CUORE uses natural TeO$_{2}$ crystals allowing for the investigation of this rare electron capture due to the natural abundance of $^{123}$Te. 
We measure peaks at 4.70 $\pm$ 0.01 keV and 30.6 $\pm$ 0.1 keV, with corresponding partial half-lives of $\mathrm{3.51 \pm 0.22(stat.)^{+0.32}_{-0.00}(sys.)\times10^{18}}$ years and $\mathrm{5.14\pm 0.33(stat.)^{+1.33}_{- 0.91}(sys.)\times10^{19}}$ years, respectively. 
No peak due to the L3-shell capture is observed, and we set an upper limit on the L3/K capture ratio of 0.21 (90\% C.I.). Previous calculations confirm the observed L1/K ratio, but they predict the L3 line to be the most intense line. However, recent calculations that employ a complete and non factorized treatment of transition amplitudes replicate experimental observations while maintaining a realistic transition amplitude. 

\end{abstract}

\maketitle


Weak nuclear transitions with extremely low decay probabilities provide a unique benchmark for testing our understanding of fundamental physics under conditions that are otherwise inaccessible. Among these processes, the electron capture (EC) decay of $\mathrm{^{123}Te}$ occupies a particularly distinguished position. As a second forbidden unique process, suppressed by both the large change in angular momentum between the nuclei, $\Delta$J = 3, and the small Q-value, 51.912(67) keV~\cite{qvalue}, it is one of the rarest naturally occurring weak decays, with a half-life longer than 10$^{18}$ years~\cite{NewLimits}. Its exceptional suppression amplifies the role of subtle nuclear and atomic effects, making it a sensitive benchmark for theoretical descriptions of forbidden weak transitions. Its rate depends on a delicate interplay between nuclear matrix elements, atomic wave functions, exchange and overlap corrections, and the available phase space. As a consequence, the decay provides a stringent test of modern calculations of EC processes, which are increasingly relevant in several areas such as neutrino physics and nuclear astrophysics~\cite{KOSTENSALO2019542,best,Giunti:2022btk,Adelberger:2010qa}. Recent theoretical work has highlighted how EC observables can probe details of nuclear transition densities and challenge the simplifying factorization assumptions commonly adopted in weak-interaction calculations. These considerations have emerged in studies of the long-standing gallium anomaly \cite{cadeddu2026}.

From an experimental perspective, $\mathrm{^{123}Te}$ has attracted considerable attention for decades due to long-standing discrepancies among previous measurements, which yielded half-life values that differed by several orders of magnitude. 
An experiment conducted by Watt and Glover using a gas detector with an external tellurium source claimed in 1962 to observe this EC decay from the K-shell \cite{WattGlover, NewLimits}. However, given the energy resolution of the apparatus, Sb x-rays expected at 26.1 keV were likely contaminated by Te x-rays at 27.3 keV. Another positive evidence of K-shell EC was again claimed in 1996 by one of the first $\mathrm{TeO_2}$-based cryogenic calorimeter measurements~\cite{PhysRevLett.77.3319}. 
This technique is uniquely suited to investigate low transition energy and extremely small decay rate phenomena due to the excellent energy resolution, ultra-low backgrounds, and high detection efficiency. In this case, the measurement concerns the total atomic de-excitation energy released after EC, providing a nearly ideal calorimetric approach to studying rare EC decays.
This measurement reported a half-life 6 orders of magnitude longer than that of Watt and Glover's experiment. However, $^{121}$Te can also undergo K-shell EC and produce a peak at the same energy. Although it is not a natural isotope, $^{121}$Te can be created by cosmic ray neutron capture on $^{120}$Te
which has a natural abundance of 0.09(1)\%~\cite{isotopic_abundance}. $^{121}$Te has a half-life of 19.2\,\,days, so the K-shell peak was again measured after the crystals were stored underground for several months to allow any $^{121}$Te that might have been created in the crystals to decay away. The peak had a significantly reduced intensity which led to a retraction of the previous claim of discovery of $\mathrm{^{123}Te}$ EC in favor of $\mathrm{^{121}Te}$~\cite{NewLimits}. A limit on the partial half-life of $\mathrm{^{123}Te}$ K-shell capture was placed, $T^K_{\frac{1}{2}} > 5 \times 10^{19}$ years. In light of all of this, a positive measurement of EC in $^{123}$Te is still sought after.

The Cryogenic Underground Observatory for Rare Events (CUORE), the first ton-scale cryogenic calorimeter experiment, provides a unique opportunity to study this elusive process due to the unprecedented TeO$_2$ exposure and low-background environment. In this work, with the 2 ton$\cdot$yr TeO$_2$ exposure of CUORE, we perform the most sensitive search to date for the EC decay of $\mathrm{^{123}Te}$. The observation of characteristic de-excitation signatures associated with K- and L1-shell capture provides necessary experimental input for the study of forbidden weak transitions, the validation of atomic and nuclear calculations, and a broader understanding of EC phenomena relevant to nuclear and astroparticle physics. In this view, we reference a new framework, that shows how the capture probabilities can be realistically suppressed to corroborate experimental data.

\paragraph{\label{par:cuore}CUORE Data---}
CUORE consists of 988 natural TeO$_2$ crystals, in which the isotopic abundance of $\mathrm{^{123}Te}$ is 0.89(3)\%~\cite{isotopic_abundance}. Each crystal is equipped with a Neutron Transmutation Doped Germanium thermistor to convert heat subsequent to energy releases into an electrical signal~\cite{ScienceCUORE2025}.
It is located at the Laboratori Nazionali del Gran Sasso, in Italy, beneath a mountain range which provides $\sim$3600 meter water equivalence of rock overburden, shielding the detector from environmental radiation and reducing the muon flux by 6 orders of magnitude~\cite{Mei:2005gm}. The facility has additional shielding made of modern and Roman lead. CUORE detectors and the Roman lead shield are enclosed inside the thermal shields of the cryostat made of copper. Each TeO$_2$ crystal is supported by PTFE pieces embedded in copper holders. All materials were selected and assay campaigns were conducted to ensure their radiopurity~\cite{bkgmodel, ALESSANDRIA201313, Benato_2018, BUCCHERI2014130}. 

In addition to the reduction of external radiation, CUORE employs methods to reduce vibrational noise, which can imitate pulses or spoil detector performance by heating the crystals. 
The cryostat support structure provides vibrational isolation 
by decoupling the detector through a Detector Suspension (DS) system which consists of a Tower Support Plate (TSP) and Y-beam which has three Minus-K mechanical insulators~\cite{cryostat}.
Moreover, a denoising algorithm has been employed to predict and suppress the characteristic environmental noise frequencies in the detector using information from auxiliary devices around the detector~\cite{denoising}. 
The vibrational noise mitigated by these methods has been shown to enhance the detector's sensitivities to keV-scale physics~\cite{LEpaper}.

CUORE continuously takes data at a sampling frequency of 1\,kHz for each calorimeter of the array. Data gets divided into datasets that are each about two months long. The continuous data stream gets triggered at a later stage by an offline trigger called the Optimum Trigger (OT) \cite{SDiDomizio_2011OT}. This triggering technique was developed for CUORE Crystal Validation Run 2 (CCVR2) and CUORICINO and allowed for a lower energy threshold and greater pulse shape discrimination. The OT looks for signals exceeding the baseline after applying to the waveforms the Optimum Filter, a matched filter to maximize the signal-to-noise ratio. The trigger threshold is determined as the energy at which a calorimeter has a detection efficiency of 90\%. This efficiency is evaluated by artificially injecting pulses into noise waveforms. 
 
\begin{figure}[h]
\centering
\includegraphics[width=0.8\linewidth] {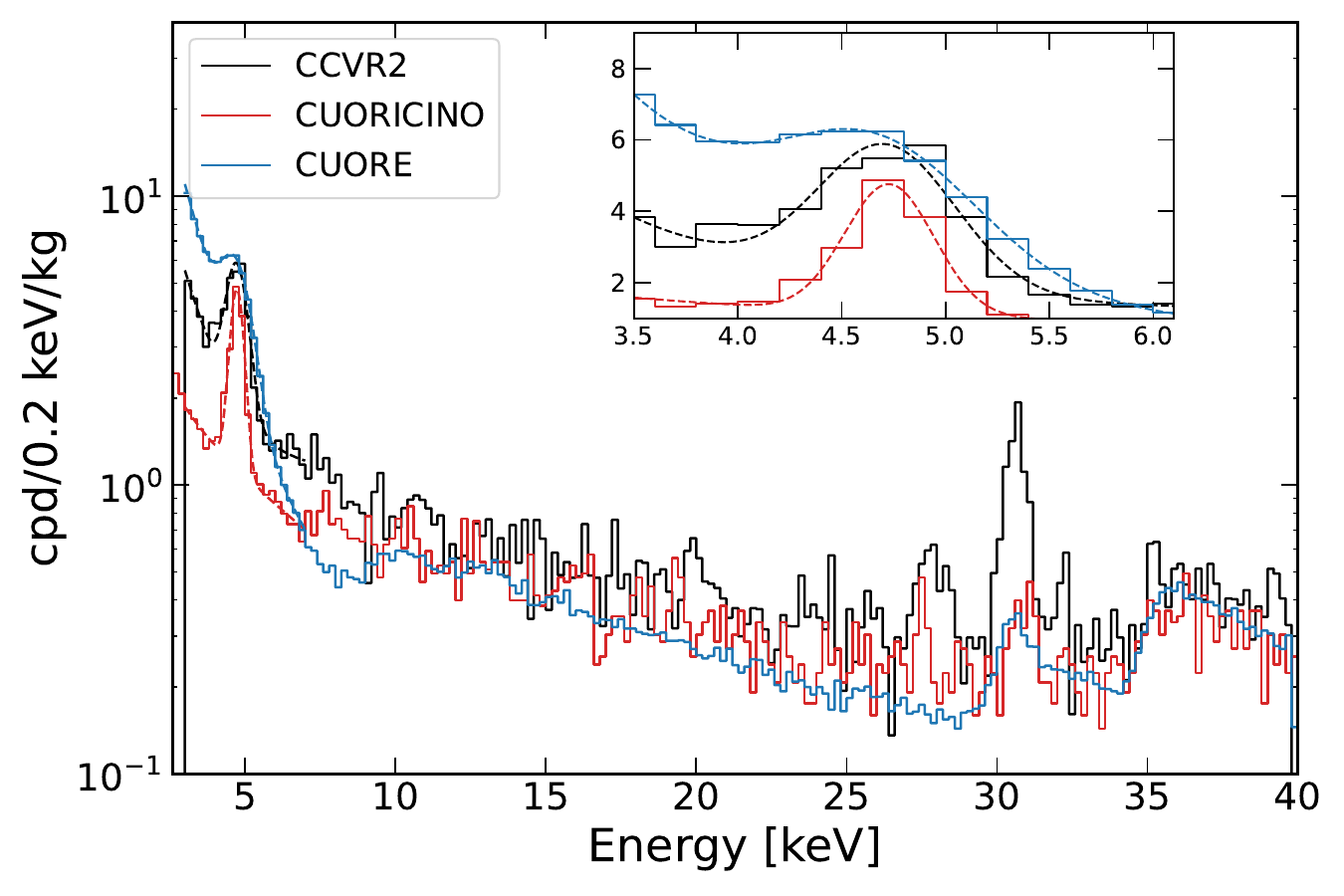}
\caption{
Energy spectra measured with CUORICINO, CCVR2, and CUORE. The signal rates for CUORE and CCVR2 are weighted by a pulse shape efficiency based on a cut on $\chi^2_{OF}$ and detection efficiencies evaluated using injected thermal pulses. The CUORICINO data presented is unweighted by efficiencies. The higher rate of the 30.5 keV peak observed in the CCVR2 data can be attributed to cosmogenic activation of $\mathrm{^{121}Te}$ from $\mathrm{^{120}Te}$ in the crystals since the CCVR2 crystals were transported from Shanghai to LNGS shortly before the measurements. The larger K-shell electron-capture intensity of $\mathrm{^{121}Te}$ (\cite{NewLimits}) results in an increased contribution to the 30.5 keV line.
}
\label{datacomp}
\end{figure}

New analysis techniques have been implemented to investigate the spectrum of CUORE detectors that exhibit a trigger threshold lower than 3 keV~\cite{LEpaper}. By employing an optimized detector-dependent pulse shape analysis and dedicated detector selection, we obtained, for a 3 keV threshold, a total of 11.0~kg$\cdot$yr exposure with a baseline energy resolution of 1.2~keV FWHM~\cite{LEpaper}. The detector threshold was determined to be sensitive to its operating temperature. In particular, CUORE operated at two different temperatures, 12~mK and 15~mK. When the detector was at 15 mK, no calorimeters achieved a threshold lower than 3 keV. Thresholds were also found to be sensitive to the configuration of the \mbox{minus-K} vibrational isolation system. For seven of the twelve datasets that contain detectors passing the 3 keV selection cuts, the minus-K was in an optimal configuration and the number of selected detectors tripled. This data-taking period from March 2020 to April 2021, at a lower temperature and an optimal vibrational isolation configuration, is used in this analysis to optimize the resolution, corresponding to a reduced $\mathrm{TeO_2}$ exposure of 8.9 kg$\cdot$yr ($\mathrm{^{123}Te}$ exposure of 0.061 kg$\cdot$yr). The low energy spectrum of CUORE is shown along with the predecessor experiments and measurements, CUORICINO and CCVR2, in Fig.~\ref{datacomp}. CUORICINO and CCVR2~\cite{ccvr2, Cuoricino} investigated the $\mathrm{^{123}Te}$ EC signatures with a limited exposure. However, the observed peaks were not attributed to $\mathrm{^{123}Te}$ due to disagreements with the branching ratios predicted by the standard EC model. The relevant features of the three experiments are compared in Tab.~\ref{table:experiments}.

Finally, for this work only events releasing energy in a single crystal have been considered. Since the signal signature is expected to be fully contained in a TeO$_2$ crystal, this cut also rejects any possible contamination from Te x-rays which occur mainly in double-site events \cite{LEpaper}.

\begin{table}[htbp]
\centering
\caption[Summary of experimental conditions]{Summary of experimental conditions for the three experiments compared in Fig.~\ref{datacomp}. The asterisk denotes that the FWHM reported for CUORICINO is evaluated at \mbox{4.7 keV}, not baseline.}
\label{table:experiments}
\begin{tabular}{l c c c }
 \hline    
 \noalign{\vskip 1pt}
   Experiment & Year & \shortstack{Baseline FWHM \\ {[keV]}} & \shortstack{Exposure \\ {[kg$\cdot$yr]}} \\
 \hline\hline
 CUORICINO \cite{ccvr2}& 2008 & 0.52*  & 0.17  \\
 \hline
 CCVR2 \cite{ccvr2}& 2012 & 0.75 & 0.12 \\
 \hline
 CUORE (3 keV)  \cite{LEpaper} & 2020-21 & 1.2 & 8.9  \\
 \hline
\end{tabular}

\end{table}

\paragraph{\label{par:analysis}Analysis Methods---}
When an electron is captured by the $\mathrm{^{123}Te}$ nucleus, the hole resulting in the daughter atom will be filled in a deexcitation cascade. The total energy emitted in the cascade sums to the amount of energy it takes to bind an electron to the daughter's respective shell. Since the timing resolution of CUORE is on the order of 100\,ms, the detector is not sensitive to the individual x-rays but rather to the total sum of the deexcitation cascade. The signature of EC in the detector becomes a monoenergetic peak at the shell binding energy of the daughter nucleus corresponding to the shell from which the electron was captured. For $\mathrm{^{123}Te}$ EC, the daughter nucleus is Sb whose K- and L-shell binding energies are listed in Tab.~\ref{table:bindingEs}. M- and N-shells are not included in the table as the energies are below the 3 keV threshold.

\begin{table}[h]
\centering
\caption{Sb shell binding energies for K- and L-shells~\cite{xray_data_booklet}.}
\label{table:bindingEs}
\begin{tabular}{ccc}
    \hline
    \hline
    \multicolumn{2}{c}{Sb Shell} & Binding Energies\\
    \hline
    \hline
    K & 1s$_{1/2}$ & 30.5 keV \\
    \hline
    L1 & 2s$_{1/2}$ & 4.7 keV \\
    \hline
    L2 & 2p$_{1/2}$ & 4.4 keV \\
    \hline
    L3 & 2p$_{3/2}$ & 4.1 keV \\
    \hline
\end{tabular}
\end{table}

\begin{figure}
\centering
\includegraphics[width=0.8\linewidth] {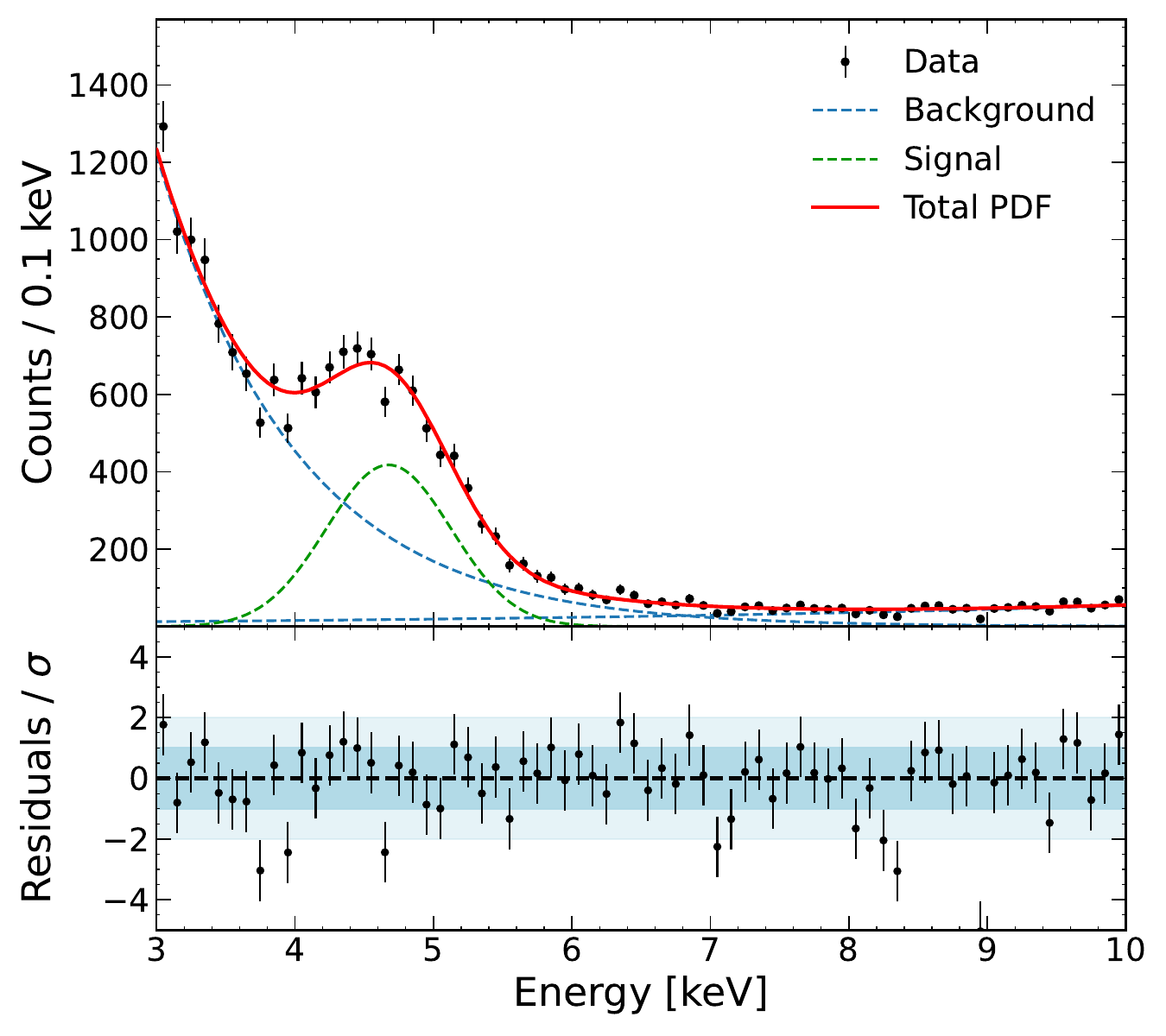}
\caption{The energy spectrum in the (3-10) keV interval is shown for a representative dataset with the best-fit model. The dashed green line shows the Gaussian signal component. The dashed blue lines show the exponential background model components. The red line shows the total PDF. The fits for the 4.7 keV peak had an average reduced ${\chi^2}$ value of 1.1 (on 64 degrees of freedom) corresponding to a p-value of 0.27.}
\label{4.7keVFit}
\end{figure}

The peak at 4.7 keV is fit dataset by dataset using the statistical toolkit RooFit~\cite{roofit} with an extended maximum likelihood fit of a composite probability density function (PDF) spanning the energy region of interest (ROI) of (3-10) keV. The signal PDF is modeled as a Gaussian allowed to float around 4.7 keV with the width fixed to the baseline resolution of the dataset. The background PDF consists of the sum of two exponential functions needed to model the shape of the spectrum at energies lower than and higher than the peak. The signal and background PDFs are weighted by the energy-dependent detection efficiencies, which are specific to each dataset. The detection efficiencies are evaluated on purely thermal pulses injected with a heater in the crystals at different energies. To work with near-threshold keV-scale events, a detector-dependent optimized pulse shape cut was applied \cite{LEpaper}. The efficiency of this cut is evaluated on the Te x-ray peaks which arise after an atomic excitation (as double-site events at 27--31~keV) and treated as constant in energy. This assumption is verified by artificially injecting pulses scaled to different energies to real noise waveforms. The study confirms that there is no strong energy dependence in the efficiency of the pulse shape cut. As further confirmation, the efficiency estimated through artificial pulses is found to be compatible (within 1$\sigma$) with that from Te x-rays. An example fit for the 4.7 keV peak is shown in Fig.~\ref{4.7keVFit} for a single dataset.  

\begin{figure}
    \centering
    \includegraphics[width=0.8\linewidth] {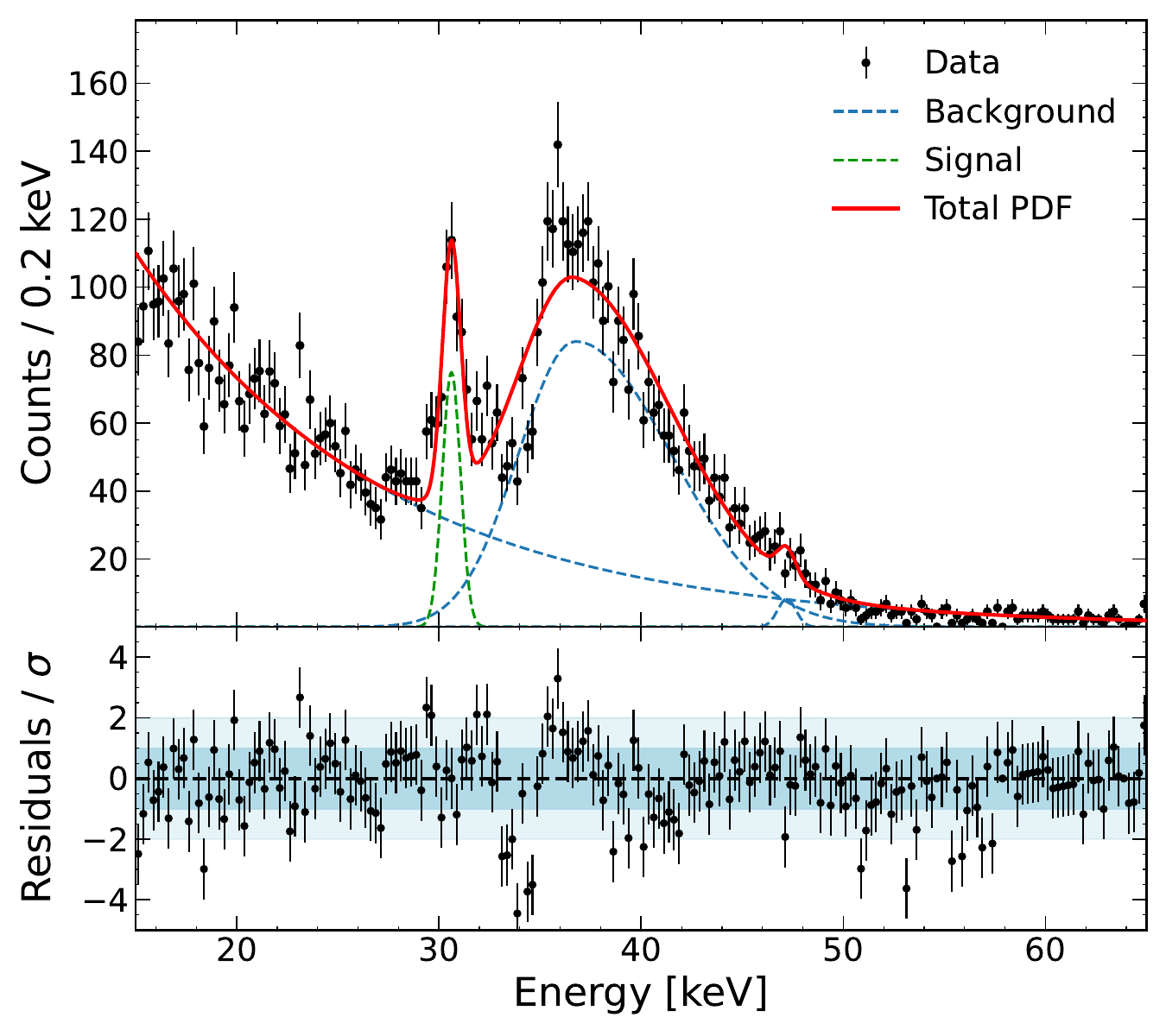}
    \includegraphics[width=0.8\linewidth] {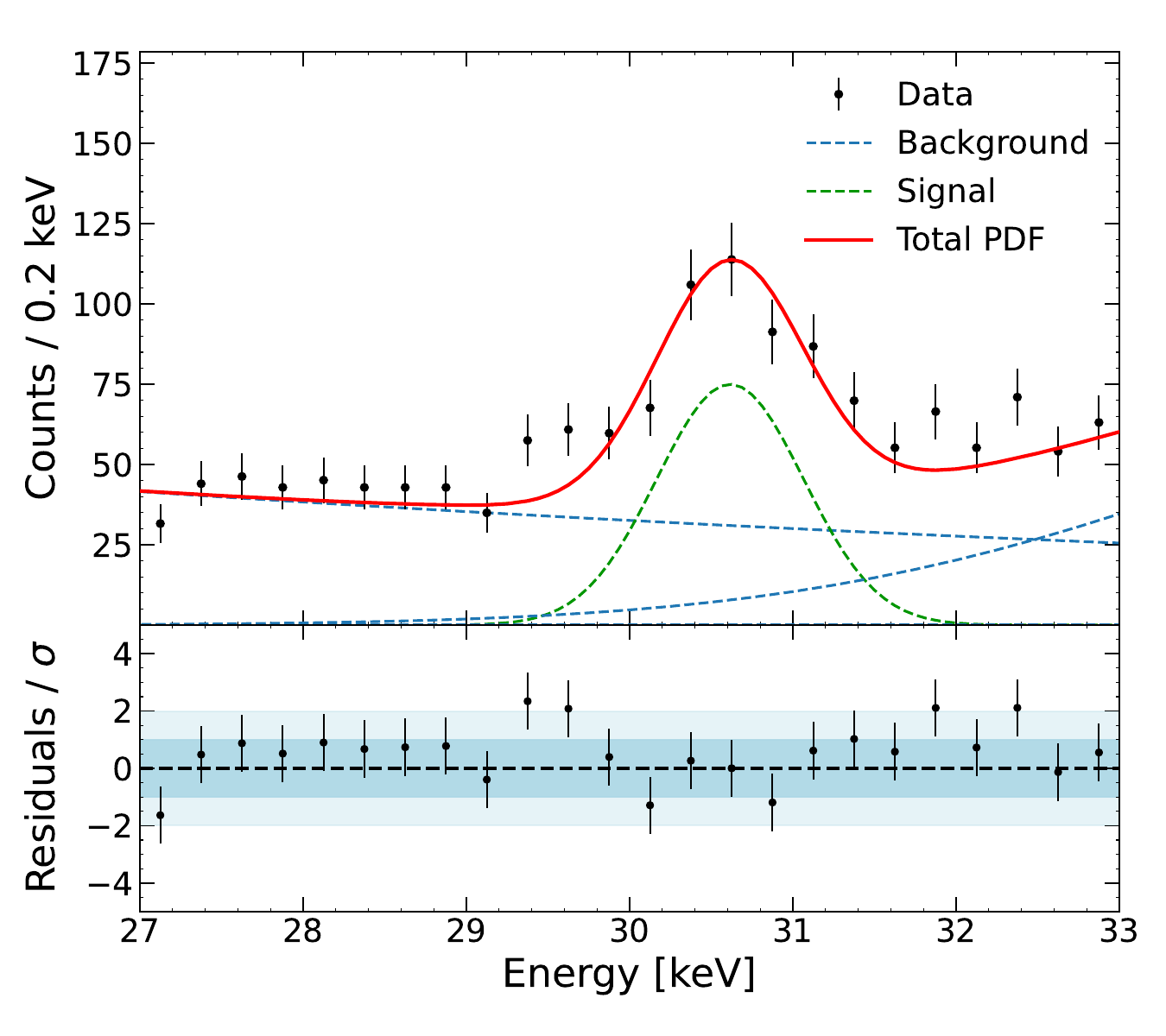}
    \caption{The fitted energy spectrum in the (15-65) keV interval is shown for a single representative dataset in the top plot with the best-fit model. The dashed green line shows the Gaussian signal component. The dashed blue line shows the exponential background component, the asymmetric Gaussian at 36 keV, and the Gaussian at 46.5 keV. The red line shows the total PDF. The full ROI fits for the 30.5\,keV peak had an average reduced $\chi^2$ value of 1.6 (on 190 degrees of freedom) corresponding to a p-value of 2.8$\times10^{-7}$ driven by the 36 keV structure. As noted in the text, this structure is modeled empirically. The bottom plot provides a view of the (27-33) keV interval to highlight the good agreement between data and the best-fit model in the energy region around the signal peak.}
    \label{30.5keVFit}
\end{figure}

For the 30.5 keV peak, an extended ROI of (15-65) keV is chosen to aid in modeling the background. In addition to a decaying component modeled as an exponential, the background contains two peak-like structures near the signal peak at 30.5 keV, the sidebands of which must be included to constrain the exponential decay. One of these structures is the 46.5 keV gamma-ray from $\mathrm{^{210}Pb}$ decaying to an excited state of $\mathrm{^{210}Bi}$. The other structure is an asymmetric peak at 36 keV, which has been previously observed~\cite{cuore-0}. Despite thorough investigation, no physical origin can be attributed and we model the peak purely phenomenologically. As described in Ref.~\cite{LEpaper} using a larger data set corresponding to a 10 keV analysis threshold, an asymmetric Gaussian was determined to be the simplest and best fitting option. The signal is modeled as a Gaussian allowed to float around 30.5 keV with a width fixed to the baseline resolution of the dataset. 

To account for uncertainties in the background modeling, systematic tests are performed modifying the energy interval and background functions adopted for the fit (see Appendix \ref{systematics}).
For the 4.7 keV peak, this is done by reducing the fit ROI to (3-7) keV and modeling the background as a single exponential function. For the 30.5 keV peak, two systematic tests are investigated. The first involves reducing the fit ROI to (27-33) keV to exclude the structure around $\sim$36 keV, and modeling the background as a single exponential. The second test involves adding a Gaussian to the right of the 30.5 keV peak. At these energies (32-34 keV), the residuals suggest a possible excess of events, of uncertain origin. 

The L2- and L3-shell peaks are not visible above background, but their contribution is nonetheless investigated. The region between (3-7) keV is fit including the visible L1-shell peak and either the L3-shell or L2-shell peak. All peaks are modeled with a Gaussian and the continuous background is modeled as a single exponential. The mean energy of the L3(L2)-shell is fixed to its nominal value of 4.1(4.4) keV while the mean of the L1-shell is allowed to float. The width of all Gaussians is fixed to the baseline value while their branching ratio is set to float between 0 and 1. In this context, we sum all the data, in terms of detector-dataset pairs, available at a threshold of 3 keV, with the purpose of increasing the sensitivity of the L3- and L2-shell peaks. 

\begin{figure}[h]
\centering
\includegraphics[scale=.4] {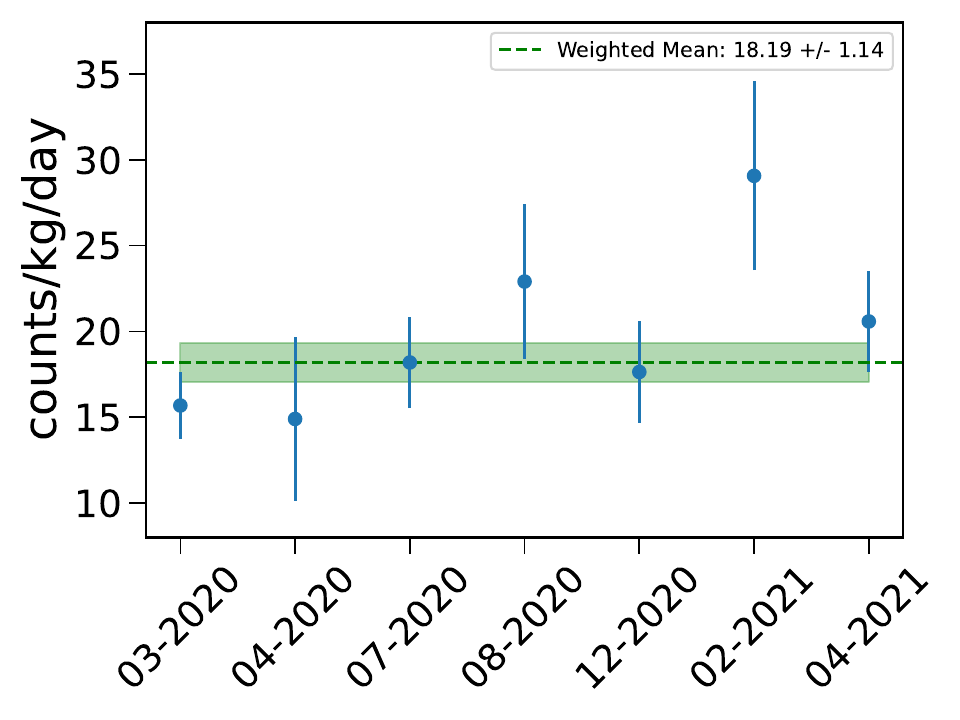}
\includegraphics[scale=.4] {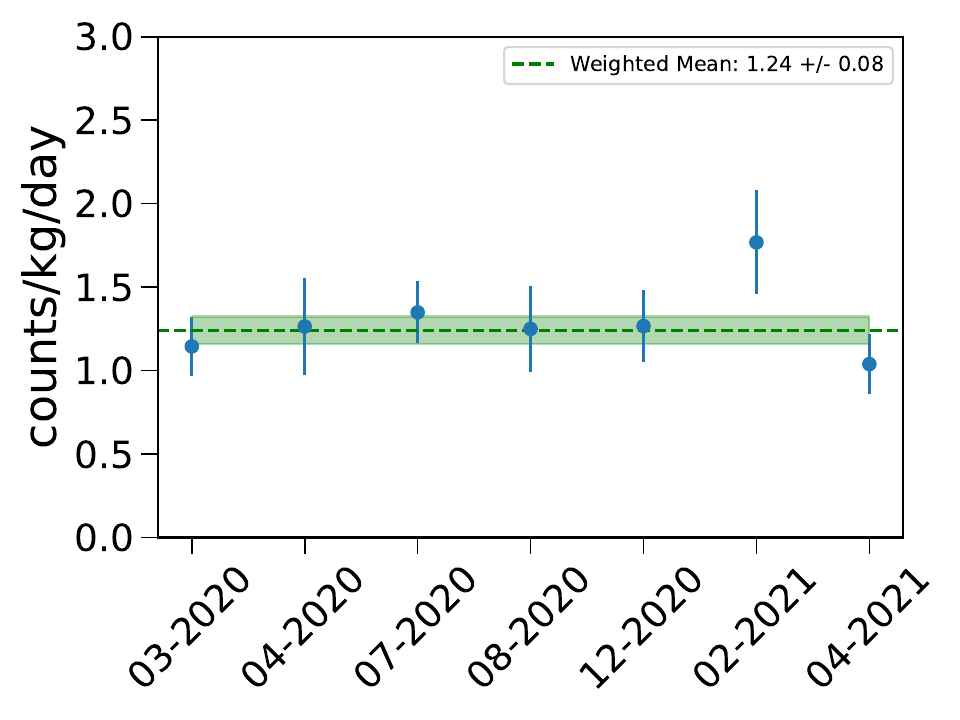}
\caption{The signal rates as a function of time for both the 4.7 keV (top) and 30.5 keV (bottom) peaks. The rates are weighted by the pulse shape efficiency and detection efficiencies. The error bars include statistical errors on the number of signal events and all efficiencies.}
\label{signalrates}
\end{figure}

\paragraph{\label{par:results}Results---}
Both the L1-shell and K-shell peaks are found to have a constant signal rate over time, as shown in Fig.~\ref{signalrates}. The error-weighted average signal rate for the 4.7 keV peak is found to be 18.19 $\pm$ 1.14(stat.)$^{+0.00}_{-1.65}$(sys.) counts/kg/day. The error-weighted average rate for the 30.5 keV peak is found to be 1.24 $\pm$ 0.08(stat.)$^{+0.22}_{-0.32}$(sys.) counts/kg/day.

In the hypothesis of $^{123}$Te EC, the L1- and K-shell partial half-lives are evaluated as:
\begin{equation}
    T_{1/2} = \frac{ln(2)\cdot N_A\cdot n \cdot \alpha}{S}
\end{equation}

\noindent where $N_A$ is Avogadro's number, $n$ is the number of $\mathrm{TeO_2}$ moles in one kg, $\alpha$ is the isotopic abundance of $\mathrm{^{123}Te}$, and $S$ is the efficiency-corrected signal rate of the L1- or K-shell peak. From this equation, we obtain an L1-shell partial half-life of $\mathrm{3.51 \pm 0.22(stat.)^{+0.32}_{-0.00}(sys.)\times10^{18}}$ years and a K-shell partial half-life of $\mathrm{5.14\pm 0.33(stat.)^{+1.33}_{- 0.91}(sys.)\times10^{19}}$ years.

\begin{table}[t]
\caption{Intensity of L-shell lines with respect to the K-shell line for the EC of $^{123}$Te. The first column contains the experimental results reported in this paper, including systematic effects. When the posterior on at least one of the shell rates is compatible with zero, we quote the 90\% C.I. as a limit on the ratio. The second column, Model 1, contains the results of the standard, factorized EC model including atomic effects \cite{cadeddu123te}. The third column reports L1/K and L2/K ratios predictions within a framework beyond leptonic wavefunction factorization \cite{cadeddu123te}. The L3/K ratio in the third column is set to zero to constrain the transition density.
}

  \label{tab:ratios}
   \begin{tabular}{rcccc}
    \hline
      \multirow{2}{*}{Shell Ratio} & \multicolumn{2}{c}{This work} & \multirow{2}{*}{Model 1} & \multirow{2}{*}{Model 2} \\
      \cline{2-3}
       & Mode & Syst. & & \\
    \hline
      L1/K & 14.4 $\pm$ 0.8 & $^{+ 6.0}_{-3.0}$ & 14.8 &  15.1\\
    \hline
      L2/K & {$<$0.31} & {$<$0.50} & 0.39 & 0.37 \\
    \hline
      L3/K & {$<$0.13} & {$<$0.21} & 358 & {0 (see caption)} \\
    \hline
  \end{tabular}
  
\end{table}

The L1-shell peak is the only L-shell line observed over background in CUORE data. The suppression of the L2-shell line is predicted by standard EC models; however, the same models predict the L3-shell line to be the most intense line (L3/K $\sim$300). These ratio calculations are summarized in Tab.~\ref{tab:ratios}. 
Based on the observed signal rates, we obtain an L1/K capture ratio of 14.4 $\pm$ 0.8(stat.)$^{+ 6.0}_{-3.0}$(sys.) which is compatible within 0.5$\sigma$ with standard EC calculations. We accounted for L1-shell and K-shell correlated uncertainties in efficiency as reported in Appendix \ref{ratiocalcs}.

Investigating the presence of L2- and L3- shell capture results in posteriors for the rate consistent with zero within 2$\sigma$. We set upper limits at 90\% C.I. corresponding to $\Gamma_{L2}<0.52$ counts/kg/day and $\Gamma_{L3}<0.21$ counts/kg/day. We convert these into limits on the L2/K and L3/K ratios by sampling posteriors for both the L2(L3)-shell rate and the K-shell rate and dividing the two. To account for systematic uncertainty, the fits are performed using the lower systematic bound on the K-shell rate as explained in Appendix \ref{systematics}. The limit on the L2/K ratio is $<0.31$ (90\% C.I.) and $<0.50$ (90\% C.I.) accounting for systematic uncertainty which is indeed compatible with the predictions of standard capture models as summarized in Tab.~\ref{tab:ratios}. However, the limit on the L3/K ratio, namely $<0.13$ (90\% C.I.) or $<0.21$ (90\% C.I.) with systematics, indicates a discrepancy with the prediction of the standard EC model by more than three orders of magnitude. The lack of observation of the L3 peak in CUORE data challenges our current understanding of this process, suggesting the presence of an effect suppressing this line that has not yet been incorporated into models.

\paragraph{\label{par:interpretation}Interpretation---}

The standard approach to EC assumes a factorization of the lepton wavefunction and nuclear matrix elements. Recently, it has been suggested that this factorization may not hold~\cite{cadeddu2026}, especially for highly forbidden transitions such as the second unique forbidden transition in $^{123}$Te EC. A semi-microscopic transition density with several lobes appears capable of canceling the L3/K ratio while preserving the L1/K and L2/K ratios~\cite{cadeddu123te}. The results of Ref.~\cite{cadeddu123te} are listed in the final column of Tab.~\ref{tab:ratios}. In addition, the same transition density gives a half-life ~20 times longer than the factorized estimate because of the stong cancellation of the L3 contribution, in line with the observed long half-life.

\paragraph{\label{par:conclusion}Conclusion---}
We presented the observations of $\mathrm{^{123}Te}$ L1- and K-shell EC in CUORE data. Their rates are evaluated to be $\mathrm{18.19 \pm 1.14 (stat.) _{-1.65}^{+0.00}(sys.)}$ counts/kg/day and $\mathrm{1.24 \pm 0.08 (stat.) ^{+0.22}_{-0.32}(sys.)}$ counts/kg/day, corresponding to partial half-lives of $\mathrm{3.51 \pm 0.22(stat.)^{+0.32}_{-0.00}(sys.)\times10^{18}}$ years and $\mathrm{5.14\pm 0.33(stat.)^{+1.33}_{- 0.91}(sys.)\times10^{19}}$ years, respectively. The observation of $\mathrm{^{123}Te}$ EC is the first observed second forbidden unique EC decay with a Q-value below 100 keV. 

These peaks have been persistently observed in different $\mathrm{TeO_2}$ experiments, but no measurement has been claimed as the intensities of these lines have disagreed with theoretical predictions. The work in Ref.~\cite{cadeddu123te} has shown that a more refined evaluation of the weak transition density can result in significant deviations in EC rates as compared to standard EC models, providing a possible explanation for our observations. Additionally, a data collection period can take place after an update of the cryogenic facility \cite{ScienceCUORE2025} in view of CUORE's successor CUPID \cite{CUPIDbdpt, CUPIDbaseline}, with the aim of minimizing vibration-induced noise. The improved energy resolution would further consolidate this result on a larger scale array. Finally, new experiments operating tellurium cryogenic calorimeters enriched in $\mathrm{^{130}Te}$ would corroborate this result by demonstrating a suppressed rate of both the L1-shell and K-shell peak due to the depletion in $\mathrm{^{123}Te}$~\cite{ARTUSA2017321, cross1, cross2}.

\paragraph{Acknowledgments---}
The CUORE Collaboration thanks the directors and staff of the Laboratori Nazionali del Gran Sasso and the technical staff of our laboratories.
This work was supported by the Istituto Nazionale di Fisica Nucleare (INFN); by the Italian Ministry of University and Research (MIUR) through the grant Progetti di ricerca di Rilevante Interesse Nazionale (PRIN 2022, grant no. 202273P73A); by the National Science Foundation under Grant Nos. NSF-PHY-0605119, NSF-PHY-0500337, NSF-PHY-0855314, NSF-PHY-0902171, NSF-PHY-0969852, NSF-PHY-1307204, NSF-PHY-1314881, NSF-PHY-1401832, NSF-PHY-1913374, and NSF-PHY-2412377; Yale University, Johns Hopkins University, and University of Pittsburgh. Contributions from Johns Hopkins University, funded by the Packard Foundation, included data analysis, data processing, software development, and remote detector monitoring.
This material is also based upon work supported by the US Department of Energy (DOE) Office of Science under Contract Nos. DE-AC02-05CH11231 and DE-AC52-07NA27344; by the DOE Office of Science, Office of Nuclear Physics under Contract Nos. DE-FG02-08ER41551, DE-FG03-00ER41138, DE-SC0012654, DE-SC0020423, DE-SC0019316, and DE-SC0011091.
This research used resources of the National Energy Research Scientific Computing Center (NERSC).
This work makes use of both the DIANA data analysis and APOLLO data acquisition software packages, which were developed by the CUORICINO, CUORE, LUCIFER, and CUPID-0 Collaborations.
The authors acknowledge the Advanced Research Computing at Virginia Tech and the Yale Center for Research Computing for providing computational resources and technical support that have contributed to the results reported within this paper.
The authors gratefully acknowledge Matteo Cadeddu, Nicola Cargioli, Luca Ferro, Franco Iachello and Ovidiu~Ni\c{t}escu for insightful discussions and valuable contributions to the theoretical interpretation of the measurements.

\nocite{*}

\bibliography{./main}

\appendix

\section{Systematic Checks}
\label{systematics}

\subsection{Calibration}

CUORE uses a $^{232}$Th-$^{60}$Co source to calibrate the detectors. A calibration function is fit for each detector using source peaks in the energy range of 511-2615 keV. Since there is no low energy peak used in the evaluation of the calibration function, the validity of the function at the keV-scale of interest to this paper was checked using Te x-rays at around 30 keV. In calibration data, the presence of Te x-rays is amplified by excitation from the calibration sources and so these x-rays can be fit reliably for each dataset-detector pair. The shift between the reconstructed energy and the nominal energy was evaluated by dataset and found to be 0.10 $\pm$ 0.06 keV for the main peak and 0.21 $\pm$ 0.19 keV for the secondary peak. To validate the energy calibration down to the detector threshold, we searched for 3.2 keV x-rays in coincidence with the 1461 keV gamma peak from $^{40}$K in multi-site events. As reported in Ref. \cite{LEpaper}, events were found clustering around the expected energy.

\subsection{Efficiencies}

In CUORE, the detection efficiencies are evaluated using a sequence of pulses corresponding to different energies that are injected from a heater attached to each detector, also referred to as pulser events. The detection efficiencies include trigger, energy, and pile-up efficiency. The trigger efficiency is defined as the fraction of triggered pulser events over the total number of pulser events injected. The energy efficiency is the number of pulser events reconstructed within 3$\sigma$ of the preset energy divided by the number of pulser events reconstructed within 10$\sigma$. Finally, the pile-up efficiency reflects the loss of pulser events that get discarded due to another event within the time window. For pulse shape discrimination at keV-scale energies, a cut on a $\chi^2$ pulse shape variable derived from the Optimum Filter is used. The efficiency of this cut is evaluated by a simultaneous fit to the Te x-rays for events accepted and those rejected by the cut. The resulting efficiency is assumed to be constant with energy. The procedure is supported by a study conducted with injected software pulses which showed no energy dependence on the efficiency of the pulse shape cut for the energy range of 5 to 70 keV. The efficiencies for the selected detectors with 3 keV threshold are reported in Ref. \cite{LEpaper}.

\subsection{ROI/Background Model}
\label{systematics}
\begin{figure}
    \centering
    \includegraphics[width=.8\linewidth] {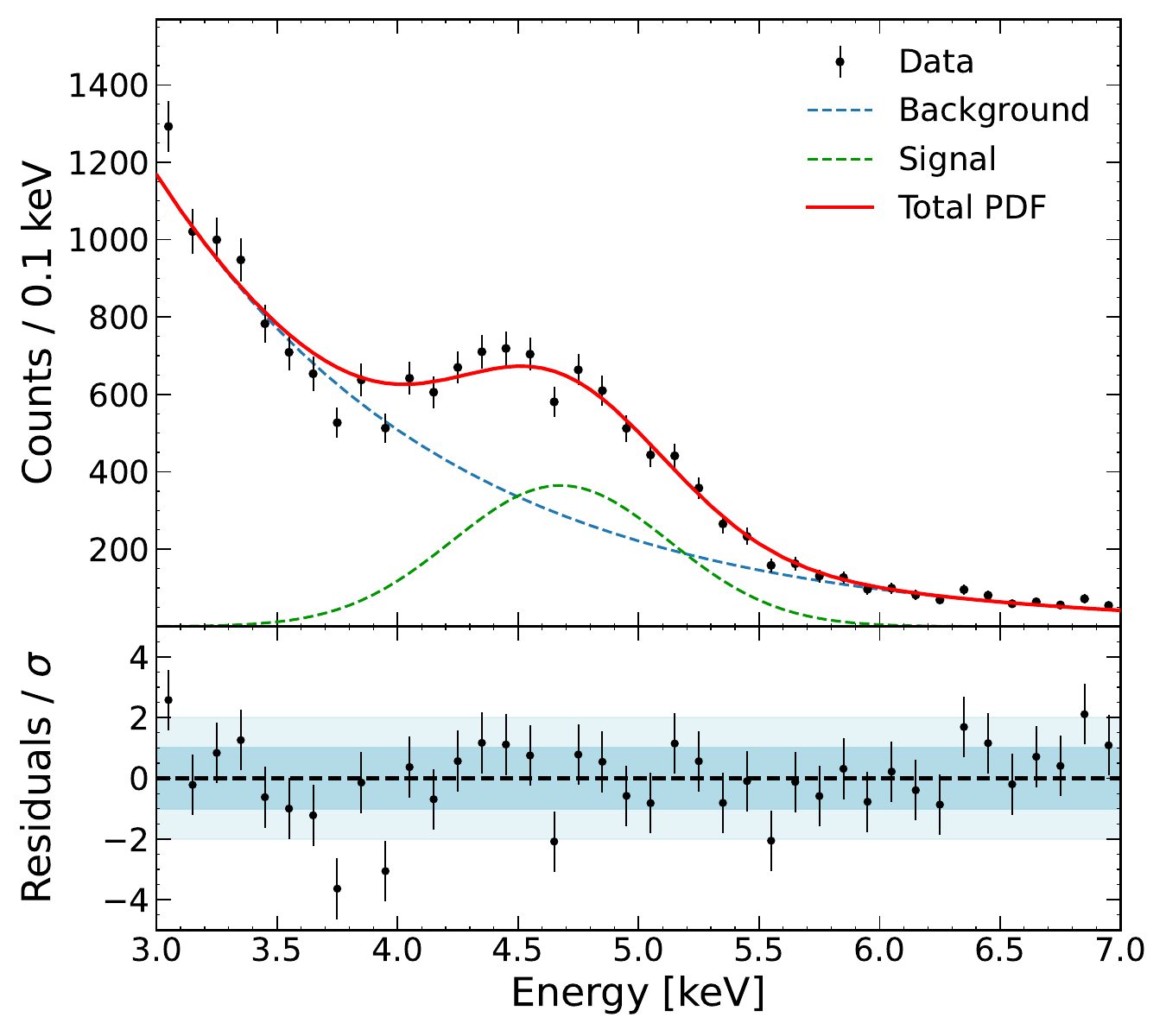}
    \caption{Example fit of the 4.7 keV peak for the fitting framework with only a single exponential background component and a reduced ROI of (3-7) keV.}
    \label{spectrum_1exp}
\end{figure}

Below 200 keV the accuracy of the background reconstruction is reduced, therefore, the impact of the background model on the L1-shell and K-shell peak was investigated. For the 4.7 keV peak, while the reference fit consists of two exponential functions in the (3-10) keV ROI, we also tested a single exponential and a restricted ROI of (3-7) keV to cut out the flat continuum past 6 keV (see Fig. \ref{spectrum_1exp}). The resulting rate is lower than the reference rate, namely 16.54 $\pm$ 1.03 counts/kg/day.

\begin{figure}[!htbp]
    \centering
    \includegraphics[width=.8\linewidth]{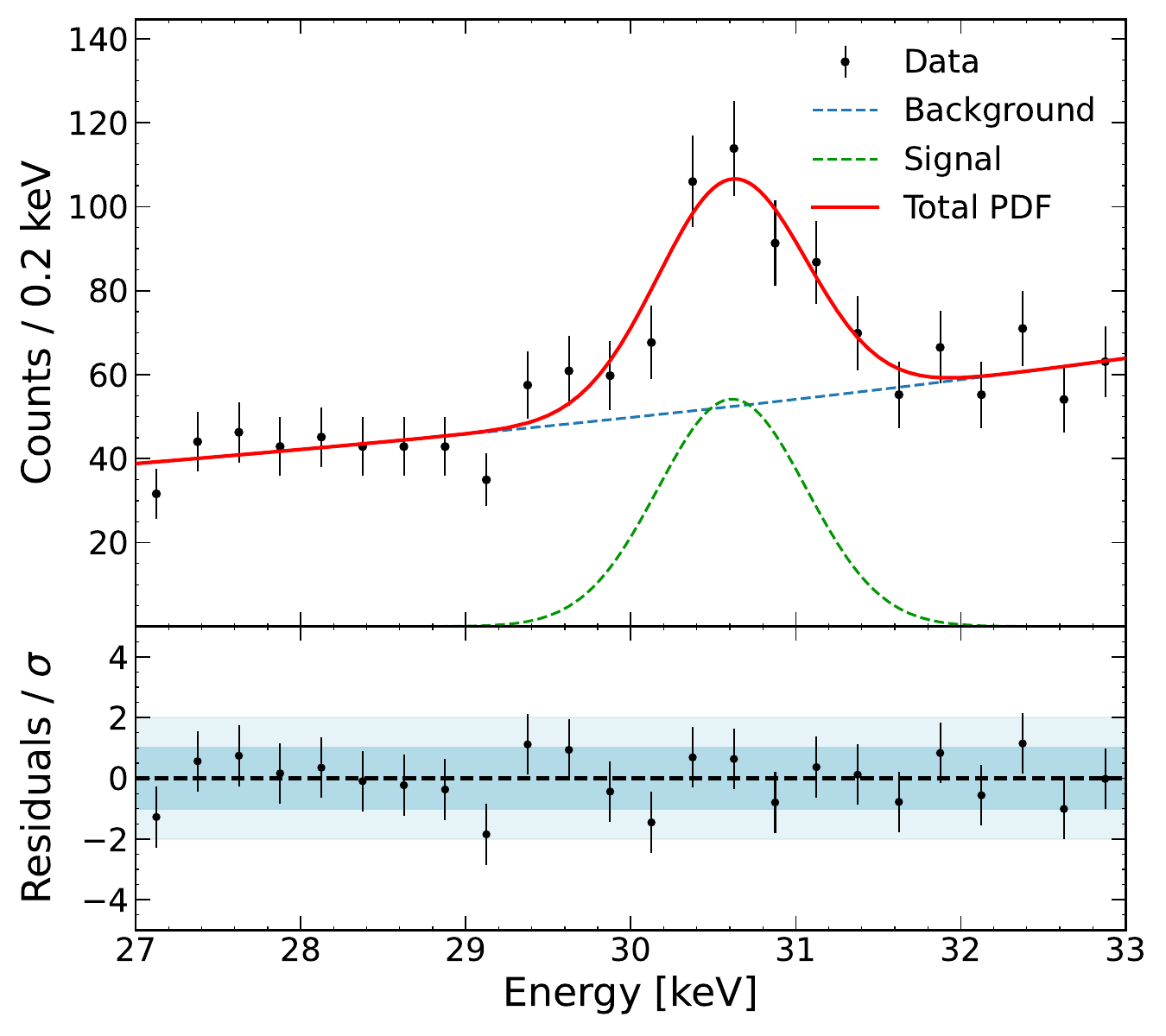} 
    \caption{The energy spectrum in the (27-33) keV interval is shown for a single representative dataset. The dashed green line shows the Gaussian signal component. The dashed blue line shows the single exponential background component. The red line shows the total PDF. }
    \label{spectrum_redROI}
\end{figure}

For the 30.5 keV peak, the reference rate includes an additional two physics-like structures of which the one at 36 keV is not well understood. The peak was fit using a reduced ROI of (27-33) keV to avoid all other major spectral features and isolate the 30.5 keV peak. This implicitly changes the background model to a single exponential. Due to the excess of events to the right of the 30.5 keV peak, fitting a small ROI window results in an underestimate of the rate because the background is fit as an almost flat line as opposed to the decaying exponential that describes the continuum above 50 keV, as shown in Fig.~\ref{spectrum_redROI}. The resulting rate is 0.92 $\pm$ 0.07\,counts/kg/day. Additonally, the existence of a $^{210}$Pb L-shell conversion electron at $\sim$30 keV was discovered in simulation. While the exact impact of this can't be quantified exactly, it is expected that the systematic test described in this section, which reflects the most conservative estimate of background, absorbs any potential overlap between this conversion electron and the 30.5 keV peak. 
As a cross-check, an additional Gaussian component with its mean constrained to the interval $[29.6,\,30.4]$~keV was included in the fit. With this component, the main peak is reconstructed at a slightly higher energy ($\sim$31~keV), and its fitted rate stays within the range obtained from the reduced-ROI systematic test.

\begin{figure}[!htbp]
    \centering
    \includegraphics[width=.8\linewidth]{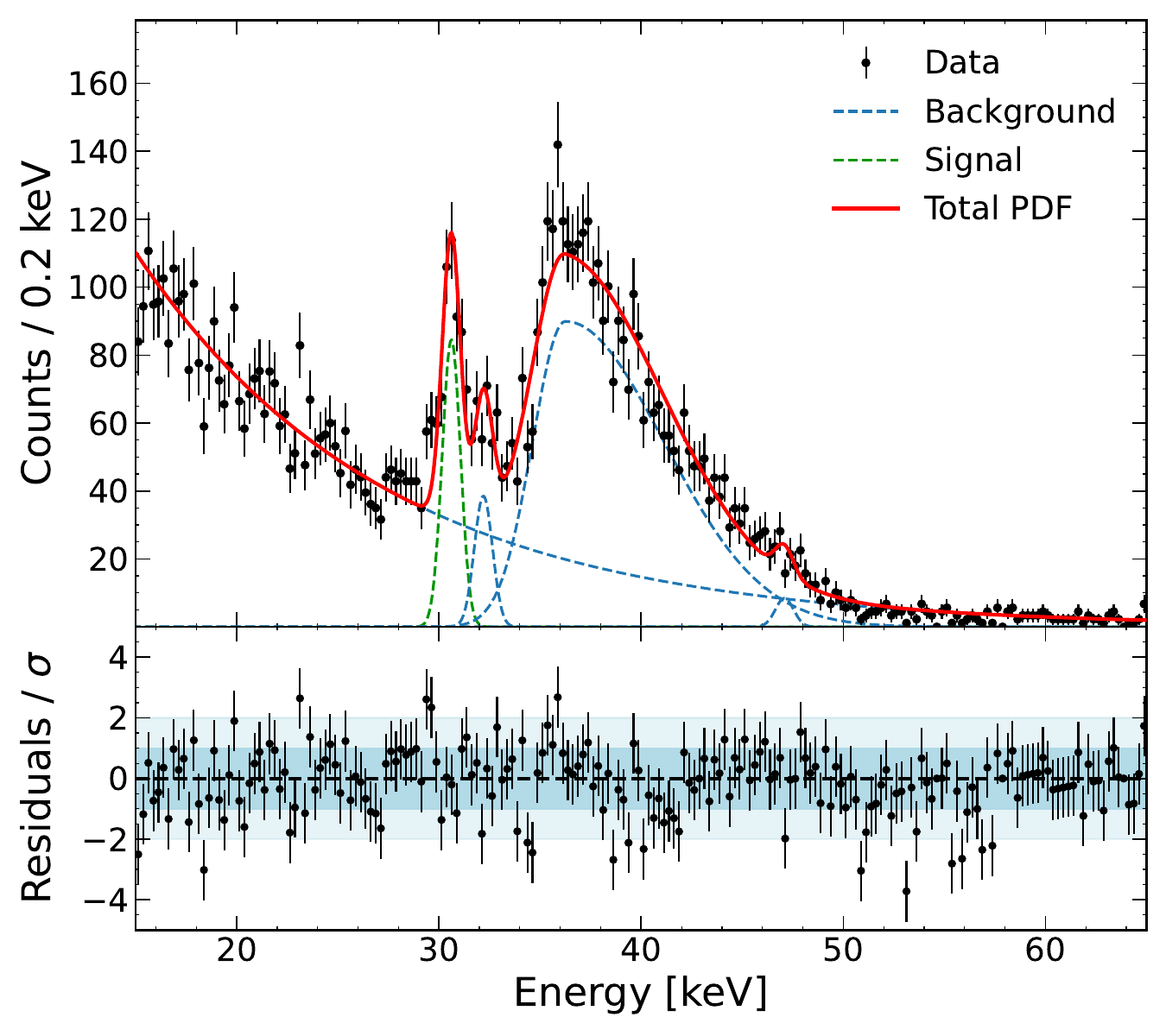}
    \includegraphics[width=.8\linewidth] {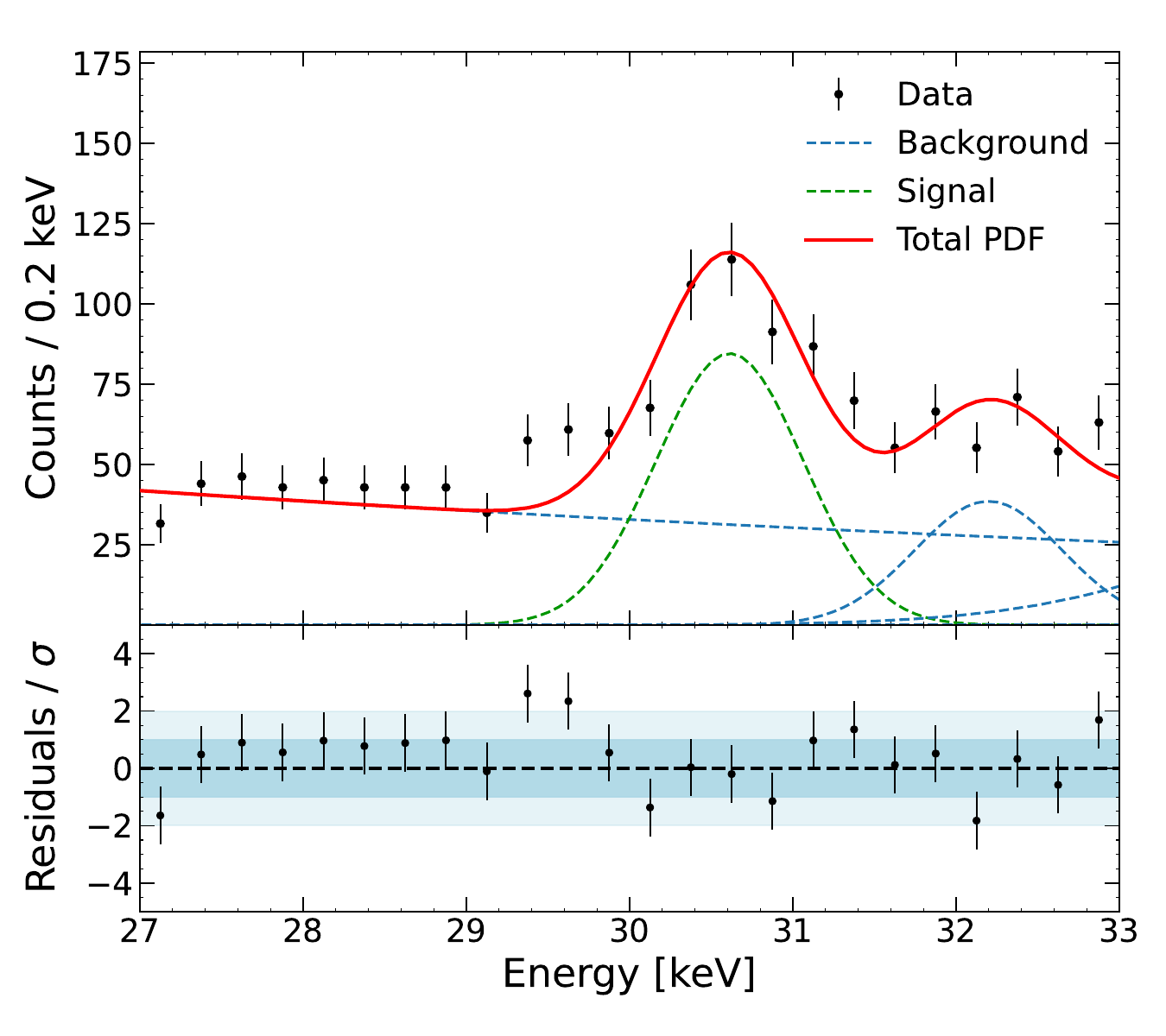}  
    \caption{The energy spectrum in the (15-65) keV interval is shown for a single representative dataset in the top plot. The dashed green line shows the Gaussian signal component. The dashed blue line shows the exponential background component, the asymmetric Gaussian at 36 keV, the Gaussian at 46.5 keV, and the additional Gaussian around 32 keV used to constrain the excess of events to the right of the 30.5 keV peak. The red line shows the total PDF. }
    \label{spectrum_gausU}
\end{figure}

Due to the excess of events to the right of the 30.5\,keV peak, one test was performed adding a Gaussian to describe this excess. A Gaussian with a floating mean ((31.7-33.7) keV) was added to the total PDF with a width fixed to baseline resolution. The peak of the additional Gaussian is fit to an average mean of 32.17 $\pm$ 0.09 keV. However, the shape of the excess is not well-described by a Gaussian as shown in an example fit in Fig.~\ref{spectrum_gausU}. Adding this Gaussian increases the signal rate. The error-weighted average for these fits is 1.46\,$\pm$\,0.09\,counts/kg/day. 

\section{Capture Ratio Calculations}
\label{ratiocalcs}
The L1/K ratio was calculated using a Monte Carlo sampling method to account for correlations between the efficiencies related to the L1 and K shell peaks. The pulse shape and energy efficiencies are constants that are shared between the two rate calculations. Similarly, the detection and pile-up efficiencies are defined by a single logistic curve for each dataset. Since the efficiency curves are common between the L1 and K-shell peaks the correlations that result are accounted for by sampling each curve's parameters within its statistical uncertainty to calculate the rates at 4.7 keV and 30.5 keV and derive an L1/K ratio for each sampling. In total, one million samples were used. 
The L1/K ratios for each dataset were used to extract an error-weighted average rate of 14.4 $\pm$ 0.8 counts/kg/day. The error here has been scaled with the PDG scale factor method to account for $\chi^2/d.o.f.>$ 1, namely 2.2.

For the L2/K and L3/K ratios, in which we are placing a limit rather than making a measurement, we use posteriors of the L2(L3) and K rates from fits performed using the Bayesian Analysis Toolkit (BAT \footnote{\href{http://mpp.mpg.de/bat/}{bat.mpp.mpg.de}}). Since the BAT fits are done by summing over all datasets in order to maximize the statistics, the efficiency curve must be redefined. The efficiency curves for all the used datasets are averaged and refit to a logistic curve. The fit curve's parameters are then normally sampled. For reference fits, 90\% C.I. limits on the L2/K and L3/K ratios are placed at $<$0.305 and $<$0.129, respectively. For the systematics, we used the reduced ROI fit on the 30.5 keV peak to use the lower systematic rate and get a higher limit on the ratios. From this, we set a 90\% C.I. limit on the L2/K and L3/K ratio of $<$0.503 and $<$0.212, respectively.

\end{document}